\documentclass[graphics,floatfix,amsmath,amssymb,twocolumn,aps,prl]{revtex4-2}

\usepackage{graphicx}
\usepackage{dcolumn}
\usepackage{bm}
\usepackage[utf8]{inputenc}
\usepackage[T1]{fontenc}
\usepackage{mathptmx}
\usepackage{etoolbox}
\usepackage{color}
\usepackage{natbib}
\usepackage{xcolor}
\usepackage{circuitikz}
\usepackage[normalem]{ulem}

\begin{document}

\title[]{A stochastic refrigerator at the human scale}

\author{Marc Lagoin}
\author{Antoine Naert}
\author{Jean-Christophe G\'eminard}

\affiliation{CNRS, ENS de Lyon, LPENSL, UMR5672, F-69342 Lyon, Lyon cedex 07, France}

\date{\today}

\begin{abstract}
We report the experimental realization of a stochastic refrigerator that provides direct access to thermodynamic fluctuations far from the thermodynamic limit. The working fluid is reduced to a single Brownian degree of freedom successively coupled to two thermal baths, while an electronic circuit imposes the refrigeration cycles through controlled transformations, analogous to expansions and compressions. As a result, the exchanged heat, supplied work, and cycle efficiency fluctuate strongly from one realization to the next and can be measured directly over thousands of cycles. We show that a statistical-thermodynamic description accounting for the non-Gaussian energy fluctuations of the nonequilibrium reservoirs quantitatively reproduces both the average performance of the refrigerator and the full probability distributions of its stochastic thermodynamic observables.

\end{abstract}

\maketitle

Few inventions illustrate the laws of thermodynamics more vividly than the refrigerator. By continuously consuming mechanical or electrical work, refrigerators extract heat from a cold reservoir and reject it to a hotter one, thereby maintaining a temperature gradient against the spontaneous direction imposed by the second law of thermodynamics \cite{clausius1879mechanical,callen1985thermodynamics}. 
Despite the diversity of their physical realizations, most refrigerators rely on the same fundamental principle: a working fluid repeatedly undergoes a thermodynamic cycle during which it alternately exchanges heat with two reservoirs while external work is supplied \cite{callen1985thermodynamics}. 

Classical thermodynamics emerged from the study of macroscopic heat engines and heat-transfer processes \cite{carnot1872reflexions}. Implicit in this description is the assumption that the working fluid contains an enormous number of microscopic degrees of freedom which, we will see, is not mandatory. Under these conditions, relative fluctuations of thermodynamic observables become negligible compared with their mean values~\cite{hill1962thermodynamics}.
Individual thermodynamic cycles are therefore practically indistinguishable, and the machine appears deterministic. This apparent determinism, however, is not a fundamental property of thermal machines but simply a consequence of the thermodynamic limit.

When the working fluid contains only a few degrees of freedom, fluctuations of thermodynamic quantities become comparable or greater than their mean values \cite{hill1962thermodynamics}.
Heat exchanged with the reservoirs, supplied work, and even the efficiency then fluctuate from one cycle to the next, so that individual thermodynamic cycles are described by stochastic trajectories rather than deterministic ones \cite{seifert2012stochastic,verley2014unlikely,verley2014universal}.
Understanding energy conversion in this fluctuation-dominated regime has motivated the development of stochastic thermodynamics, which extends the concepts of heat, work, and entropy production to individual trajectories while remaining fully consistent with the laws of thermodynamics after ensemble averaging~\cite{sekimoto1998langevin,seifert2012stochastic,peliti2021stochastic}. 
This fluctuation-dominated regime is not merely a theoretical curiosity: biological molecular machines operate at these scales, where thermal fluctuations are intrinsic to their dynamics and chemical free energy is transduced into mechanical motion or other forms of work \cite{seifert2012stochastic}.

Despite substantial experimental progress, direct experimental investigations of complete stochastic thermal machines remain challenging \cite{ciliberto2017experiments}. 
At microscopic scales, the characteristic energy fluctuations are often of order $k_BT$, corresponding to about $10^{-21}\,\textrm{J}$ at room temperature while resolving the corresponding stochastic dynamics requires high temporal resolution~\cite{martinez2016colloidal}.
Resolving complete thermodynamic trajectories therefore requires sophisticated experimental techniques, including optical tweezers, single-molecule fluorescence, and atomic-force microscopy, together with careful statistical analyses~\cite{ciliberto2017experiments,martinez2016colloidal,blickle2012realization} 
A central experimental challenge is therefore to resolve fluctuations on the scale of $k_BT$ with sufficient temporal resolution and statistical accuracy.

Here we adopt the opposite strategy. Rather than making the thermal machine smaller until its fluctuations become measurable, we make the fluctuations larger while keeping the machine macroscopic. Our approach combines a low-dimensional stochastic working degree of freedom with experimentally amplified energy fluctuations. The working fluid is reduced to a single Brownian degree of freedom, making every thermodynamic transformation intrinsically stochastic. At the same time, the surrounding heat baths are replaced by granular gases whose exceptionally large effective temperatures amplify energy fluctuations by several orders of magnitude. Each thermodynamic cycle can thus be analyzed individually rather than only through ensemble averages.

Granular gases are intrinsically dissipative systems maintained far from thermodynamic equilibrium by continuous mechanical vibration \cite{herrmann2013physics}. 
They therefore constitute nonequilibrium steady states rather than equilibrium thermal reservoirs \cite{goldhirsch2003rapid}. 
Nevertheless, previous studies have shown that they behave, to a remarkable extent, as effective heat baths characterized by a well-defined temperature \cite{Naert_2012,lecomte2014experimental,Chastaing2017two,Lameche21}. 
They therefore provide a convenient macroscopic platform for testing thermodynamic concepts beyond both the thermodynamic limit and equilibrium.

The present work builds upon a series of experiments initiated by Naert \cite{Naert_2012}, which established granular gases as effective nonequilibrium heat baths. In these experiments, a thin metallic blade immersed in a granular gas undergoes random rotational motion due to collisions with the grains. Rigidly attached to the shaft of a DC motor, the blade forms an electromechanical Brownian particle whose voltage fluctuations provide direct access to its kinetic energy and define an effective temperature~\cite{Chastaing2017two}. Electrical coupling between two such particles was further shown to produce an average heat flux proportional to the temperature difference between the two baths, despite their intrinsically nonequilibrium nature~\cite{lecomte2014experimental,Chastaing16}. These results provide the elementary heat-bearing degree of freedom on which we build our stochastic refrigerator.

Building on this platform, we transform the electromechanical Brownian particle into the working fluid of a refrigerator by means of an electronic circuit that imposes the successive equilibration, expansion, equilibration, and compression stages of a thermodynamic cycle. The resulting machine operates with a single stochastic degree of freedom, while the macroscopic scale of the granular gases makes each heat exchange and work input directly measurable. We thus realize a refrigerator whose individual thermodynamic cycles can be resolved experimentally, providing direct access to the fluctuations of heat, work, and efficiency.\\
 
\begin{figure*}[t!]
	\centering
	\hfill
	\includegraphics[trim={0.1cm 0cm 0cm 0cm},clip,height=0.45\columnwidth]{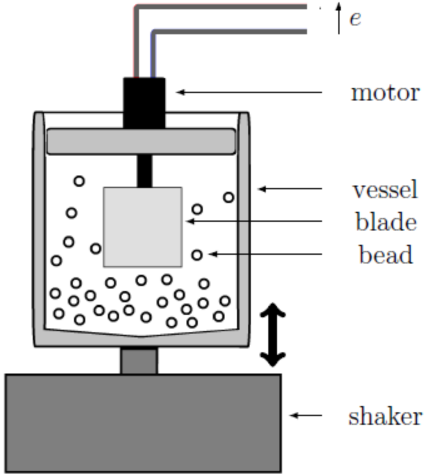}(a)
	\hfill
		\begin{circuitikz}[scale=0.7]
			\ctikzset{bipoles/length=0.8cm}
			\draw[color=red] (-1.5,-0.5)  
			node[ground]{};
			\draw[color=red] (-1.5,-0.5)
			to[R=$r_H$] (-1.5,1.6) 
			to[V,v=$e_H$] (-1.5,3); 
			\draw[color=red] (-1.5,3)  to[short,-] (-1.5,4) to[R=$R_H$] (0.5,4);	
			\draw[color=red,dashed,thick] (-2.7,-0.3) -- (-0.9,-0.3);
			\draw[color=red,dashed,thick] (-0.9,-0.3) -- (-0.9,2.8);
			\draw[color=red,dashed,thick] (-2.7,2.8) -- (-0.9,2.8);
			\draw[color=red,dashed,thick] (-2.7,2.8) -- (-2.7,-0.3);
			\draw[color=red] (-2.2,0) node{$\mathcal{M}_H$};
			
			\draw[color=blue] (12,-0.5)  
			node[ground]{};
			\draw[color=blue] (12,-0.5)
			to[R=$r_L$] (12,1.6) 
			to[V,v=$e_L$] (12,3); 
			\draw[color=blue] (12,3)  to[short,-] (12,4);
			\draw[color=blue] (10,4) to[R=$R_L$] (12,4);
			
			\draw[color=blue,dashed,thick] (10.8,-0.3) -- (12.6,-0.3) ;
			\draw[color=blue,dashed,thick] (12.6,-0.3) -- (12.6,2.8);
			\draw[color=blue,dashed,thick] (10.8,2.8) -- (12.6,2.8);
			\draw[color=blue,dashed,thick] (10.8,2.8) -- (10.8,-0.3);
			\draw[color=blue] (11.25,0) node{$\mathcal{M}_L$};
			
			\draw (4.0,4) to[short,-] (6.0,4);
			
			\draw (5,0.5)  node[ground]{} to[C=$C_1$] (5,2.5) to[short,-] (5,4); 
			\draw(6.5,2.5)  to[short,-] (6.5,2.5) to[C=$C_2$]  (6.5,0.5)  node[ground]{};
			\draw (5,2.5) to[short,-] (5.5,2.5);
			\draw (6,2.5) to[short,-] (8.5,2.5); \draw (9,2.5) to[short,-] (9.25,2.5);
			\draw(9.25,0.5)  node[ground]{} to[R=$R_{Z}$]  (9.25,2.5)   ;
			\draw (2,2.5) to[short,-] (2.5,2.5); \draw (3,2.5) to[short,-] (5,2.5);
			\draw (1.75,1.25) rectangle (2.25,1.75)  ;\draw (2,1.5) node{$\mathbb{G}$};
			\draw (2,2.5) to[short,-] (2,1.75); \draw (2,1.25) to[short,-] (2,-1);
			\draw (2,-1) to[short,-] (8.25,-1) to[short,-] (8.25,2.5);
			
			\draw[color=olive,dashed, thick] (3.7,-0.5) -- (7.8,-0.5) ;
			\draw[color=olive,dashed,very thick] (7.8,-.5) -- (7.8,3.3);
			\draw[color=olive,dashed,very thick] (3.7,3.35) -- (7.8,3.35);
			\draw[color=olive,dashed,very thick] (3.7,3.3) -- (3.7,-0.5);
			\draw[color=olive] (5.75,0.75) node{$\cal C$};
			
			\draw[color=red]  (3.5,4)to[short,-*](3.5,4);
			\draw[color=red,very thick](4,4)-- +(150:0.46);
			\draw[color=red]  (4,4)to[short,*-](4,4);
			\draw (3.75,4.5) node{\textbf{\color{red}$s_H$}};
			
			\draw[color=blue]  (6,4)to[short,-*](6,4);
			\draw[color=blue,very thick](6.5,4)-- +(150:0.46);
			\draw[color=blue]  (6.5,4)to[short,*-](6.5,4);
			\draw (6.25,4.5) node{\textbf{\color{blue}$s_L$}};
			
			\draw[color=black]  (8.5,2.5)to[short,-*](8.5,2.5);
			\draw[color=black,very thick](9,2.5)-- +(150:0.46);
			\draw[color=black]  (9,2.5)to[short,*-](9,2.5);
			\draw (8.75,3) node{\textbf{\color{black}$s_Z$}};
			
			\draw[color=olive] (6,2.5)to[short,-*](6,2.5);
			\draw[color=olive,very thick](6,2.5)-- +(150:0.46);
			\draw[color=olive]  (5.5,2.5)to[short,*-](5.5,2.5);
			\draw (5.75,3) node{\textbf{\color{olive}$s_D$}};
			
			\draw[color=darkgray] (3,2.5)to[short,-*](3,2.5);
			\draw[color=darkgray,very thick](3,2.5)-- +(150:0.46);
			\draw[color=darkgray]  (2.5,2.5)to[short,*-](2.5,2.5);
			\draw (2.75,3) node{\textbf{\color{black}$s_G$}};
			
			
			\draw[-latex,color=red] (-3,-0.75) -- (-3,3.75) ;
			\draw[color=red] (-3.5,1.25) node{\color{red}$V_H$};
			\draw[-latex,color=blue] (13,-0.75) -- (13,3.75) ;
			\draw (13.5,1.25) node{\color{blue}$V_L$};
			\draw[-latex] (3.5,0.25) -- (3.5,2.25) ;
			\draw (3.25,1.25) node{$V_C$};
			
			\draw[color=red] (0.5,4)  to[short,i=$i_H$] (3.5,4) ;
			\draw[color=blue] (10,4)  to[short,i=$i_L$] (6.5,4) ;
		\end{circuitikz}
		(b)	
	\hfill
	~
	\caption{(a) Sketch of one of the blades immersed in a granular gas. (b) Electrical circuit. The red (\textcolor{red}{\textbf{-$\,$-}}) and blue (\textcolor{blue}{\textbf{-$\,$-}}) dashed boxes denote the Thevenin equivalents of the motor--blade assemblies immersed in the high- ($H$) and low-temperature ($L$) granular gases, respectively. The olive dashed box (\textcolor{olive}{\textbf{-$\,$-}}) represents the heat-bearing particle, modeled by capacitor $\textcolor{olive}{\mathcal{C}}$, which mediates the energy exchange between the two baths. Its capacitance is $C_1$ when switch $s_D$ is open and $C_1+C_2$ when it is closed. The particle is brought into contact with the high- or low-temperature bath by closing switches $s_H$ or $s_L$, respectively. Switch $s_Z$ is used to discharge capacitor $\mathcal{C}$ when required. The voltage source $\mathbb{G}$, connected through switch $s_G$, provides the external work required for the compression step (see text).}\label{fig:electronics}
\end{figure*}

{\it The experimental device} consists of two distinct parts: two granular gases maintained in a nonequilibrium steady state (NESS), and an electrical circuit that imposes the thermodynamic cycle on a heat-bearing particle (Fig.~\ref{fig:electronics}).

On the one hand, following Ref.~\cite{lecomte2014experimental}, two identical granular gases differing only by their temperature play the role of the heat baths. Each gas consists of 330 stainless-steel beads of diameter 3~mm enclosed in a cylindrical vessel (5~cm in diameter and 6~cm in height; Fig.~\ref{fig:electronics}a). The vessel, whose axis is vertical, is vigorously shaken by a permanent-magnet shaker (Bruel \& Kjaer, model 4809) driven at a frequency of 40~Hz by a power amplifier (Kepco, model BOP50-4M) supplied by a low-frequency generator (Agilent, model 3352X). The bottom of the vessel is slightly conical to enhance the transfer of momentum from the vertical to the horizontal direction, thereby improving the homogeneity of the granular gas. The two gases differ only by the amplitude of the imposed vibration. In the following, they are referred to as the low- ($L$) and high-temperature ($H$) gases, the latter corresponding to the largest vibration amplitude.

A square steel blade (2~cm $\times$ 2~cm, thickness 0.4~mm) is mounted at its centre on the shaft of a DC-micromotor (Maxon RE~10~118~386, internal resistance $r=21.2~\Omega$) attached to the upper cover of each vessel. The motors operate reversibly as both motors and generators. As a motor, the torque $\Gamma$ is proportional to the current $i$, $\Gamma = -\alpha i$,
whereas, as a generator, the electromotive force $e$ is proportional to the angular velocity $\dot{\theta}$, $e=\alpha\dot{\theta}$.
The coefficient is the same in both relations, namely $\alpha=4.27\times10^{-3}$~V\,s\,rad$^{-1}$.

The capacitor $\mathcal C$, located at the centre of the electronic circuit shown in Fig.~\ref{fig:electronics}b, plays the role of the heat-bearing particle. It can be connected to either motor, $\mathcal M_L$ or $\mathcal M_H$, by closing switches $s_L$ or $s_H$, respectively. In addition, its capacitance can be changed from $C_1$ to $C_1+C_2$ by closing switch $s_D$.
When $\mathcal C$ is connected to a motor, provided that the characteristic time of the $RC$-circuit remains much shorter than any characteristic mechanical time, the capacitor charge is $q(t)=C\,e(t)$ where $e(t)$ is the electromotive force generated by the motor. The energy stored in the capacitor is $U_C(t)=\frac{q^2(t)}{2C}$.
When the circuit is opened, this energy remains stored in the capacitor. It is useful to relate $U_C$ to the kinetic energy of the blade, $E_K(t)=\frac{1}{2}J\dot{\theta}^2(t)$,
where $J$ denotes the moment of inertia of the blade--shaft assembly. Using the motor constitutive relation $e(t)=\alpha\dot{\theta}(t)$, we obtain $U_C(t)=\frac{C\alpha^2}{J}\,E_K(t)$.

Following the usual definition adopted for granular gases, we define the blade temperature by its mean kinetic energy, $kT=\langle E_K\rangle$.
It follows that $\langle U_C\rangle=\frac{C\alpha^2}{J}\,kT$.
Therefore, $\kappa\equiv\frac{\alpha^2C}{J}$, where $C = C_1$ or $C = C_1 + C_2$ depending on the state of the switch $s_D$, is a dimensionless effective heat capacity, a factor relating the energy stored in the capacitor to the blade temperature.

The temperature of the particle is varied by changing its capacitance while keeping its charge constant. To decrease the particle temperature, corresponding to the expansion step, the capacitance is increased by closing switch $s_D$. Defining:
$\lambda=\frac{C_1}{C_1+C_2}$, the final temperature satisfies
$kT_f=\lambda kT_i$, and is therefore lower than the initial temperature, $kT_i$. The energy stored in the capacitor decreases accordingly. This process is spontaneous, and the energy difference $U_i-U_f$ is dissipated in the circuit.

Conversely, the compression step is achieved by decreasing the capacitance while keeping the charge constant, i.e. by opening switch $s_D$. If the charge were transferred entirely to capacitor $\mathcal C_1$, the final temperature would become
$kT_f=\frac{kT_i}{\lambda}$,
and the energy stored in the capacitor would increase from $U_i$ to $U_f$. Such a transformation is not spontaneous and therefore requires an external work input of at least
$W=U_f-U_i=\frac{1-\lambda}{\lambda}U_i$.
The practical implementation of this compression step is described below.\\

\begin{figure}[h!]
	\centering
	\includegraphics[trim={2cm 2cm 2cm 0.6cm},clip,width=\columnwidth]{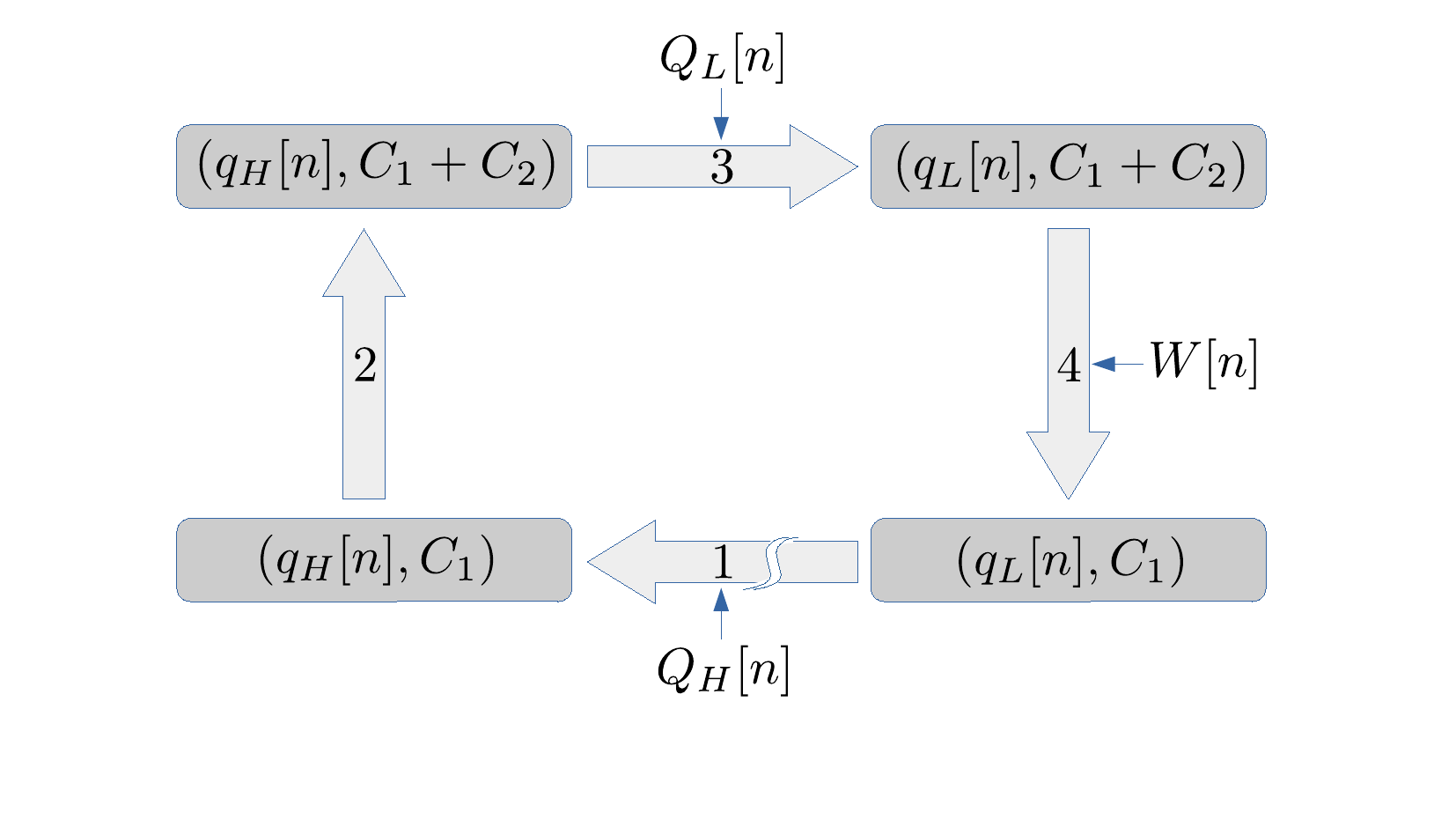}
	\caption{Sketch of the $n^{\mathrm{th}}$ cycle. The heat quantities $Q_H[n]$ and $Q_L[n]$ are transferred from the high- and low-temperature gases to the heat-bearing particle during steps (1) and (3), respectively. The compression step (4) requires an external work input $W$. Because $q_H[n]$ and $q_L[n]$ are random, successive cycles are not identical (broken arrow at step 1).}
	\label{fig:cycle}
\end{figure}
{\it Exprimental protocol.} Once the vibration amplitudes of the two granular gases are fixed, the corresponding bath temperatures $kT_L$ and $kT_H$ are set. The heat-bearing particle is then repeatedly subjected to the cycles by driving switches $s_H$, $s_L$, $s_D$, $s_Z$ and $s_G$ (static relays) with synchronous function generators. The four steps (Fig.~\ref{fig:cycle}), here described for cycle $n$ are:

\begin{itemize}

\item[(1)] \textit{Equilibration with the high-temperature bath} -- Switch $s_H$ is closed for 0.5~s while all other switches remain open. Capacitor $\mathcal{C}$, of capacitance $C_1$, is connected to motor $\mathcal{M}_H$ and then disconnected. At the beginning of the step, the particle carries the energy $U_L[n-1]/\lambda$ inherited from the previous cycle. After equilibration, its energy is $U_H[n]$. The heat transferred from the high-temperature bath to the particle is therefore
$Q_H[n]=U_H[n]-\frac{U_L[n-1]}{\lambda}$.
The state of the particle is then characterized by the charge $q_H[n]$ stored in the capacitor of capacitance $C_1$.

\item[(2)] \textit{Expansion} -- After a delay of 0.25~s, switch $s_D$ is closed while all other switches remain open. The capacitance of the particle increases from $C_1$ to $C_1+C_2$. Since the charge remains constant during this operation, the stored energy decreases from $U_H[n]$ to $\lambda U_H[n]$. The energy difference,
$(1-\lambda)\,U_H[n]$, is dissipated during the process. The particle is now characterized by the charge $q_H[n]$ and the capacitance $C_1+C_2$.

\item[(3)] \textit{Equilibration with the low-temperature bath} -- Switch $s_L$ is closed for 0.5~s while switch $s_D$ remains closed and all other switches remain open. Capacitor $\mathcal{C}$, now of capacitance $C_1+C_2$, is connected to motor $\mathcal{M}_L$ and then disconnected. The particle energy changes from $\lambda U_H[n]$ to $U_L[n]$, so that the heat extracted from the low-temperature bath is $Q_L[n]=U_L[n]-\lambda\,U_H[n]$.
The state of the particle is then characterized by the charge $q_L[n]$ and the capacitance $C_1+C_2$.

\item[(4)] \textit{Compression} -- The voltage $V_C$ across capacitor $\mathcal{C}$ is first measured, giving the charge $q_L[n]=(C_1+C_2)\,V_C$.
Switch $s_D$ is then opened, isolating capacitors $\mathcal{C}_1$ and $\mathcal{C}_2$ and reducing the particle capacitance from $C_1+C_2$ to $C_1$. After 0.25~s, switch $s_Z$ is closed to discharge capacitor $\mathcal{C}_2$ through resistor $R_Z\approx 80\,\Omega$. Simultaneously, switch $s_G$ is closed and power supply $\mathbb{G}$ (non-inverting operational amplifier circuit) imposes the voltage $V_C/\lambda$ across capacitor $\mathcal{C}_1$, thereby restoring the charge $q_L[n]$ on the heat-bearing particle. This operation requires the external work $W[n]=\frac{1-\lambda}{\lambda}\,U_L[n]$.
The state of the particle is then characterized by the charge $q_L[n]$ and the capacitance $C_1$.

\end{itemize}

Thus, during cycle $n$, the machine extracts the energy $Q_L[n]$ from the low-temperature bath (step 3) at the cost of the work input $W[n]$ (step 4). Although both quantities fluctuate from one cycle to the next, a suitable choice of the capacitances $C_1$ and $C_2$ ensures that, on average, heat is transferred from the low-temperature bath to the high-temperature bath.
The complete cycle, which lasts approximately 2~s, is repeated continuously. In practice, we use $C_1=10~\mu$F and $C_2=10~\mu$F, corresponding to $\lambda=0.5$. The resistors $R_L$ and $R_H$ ($R_H=R_L=30.0~\Omega$) shown in Fig.~\ref{fig:electronics}b are used to determine the currents
$ i_L=\frac{V_L-V_C}{R_L}$ and $i_H=\frac{V_H-V_C}{R_H}$
from the measured voltages $V_L$, $V_H$, and $V_C$. The characteristic time of the $RC$-circuit is approximately 1.4~ms. During the experiments, a data acquisition board (NI-PXI 4462, National Instruments) records the voltages $V_L$, $V_H$, and $V_C$ across motors $\mathcal{M}_L$ and $\mathcal{M}_H$ and capacitor $\mathcal{C}$ at a sampling rate of $16384$~Hz. A voltage follower is used to measure $V_C$, thereby preventing the discharge of capacitor $\mathcal{C}$ during the measurement.

\begin{figure}[h!]
\centering
\includegraphics[width=\columnwidth,trim={0cm 4.9cm 0cm 0cm},clip=true]{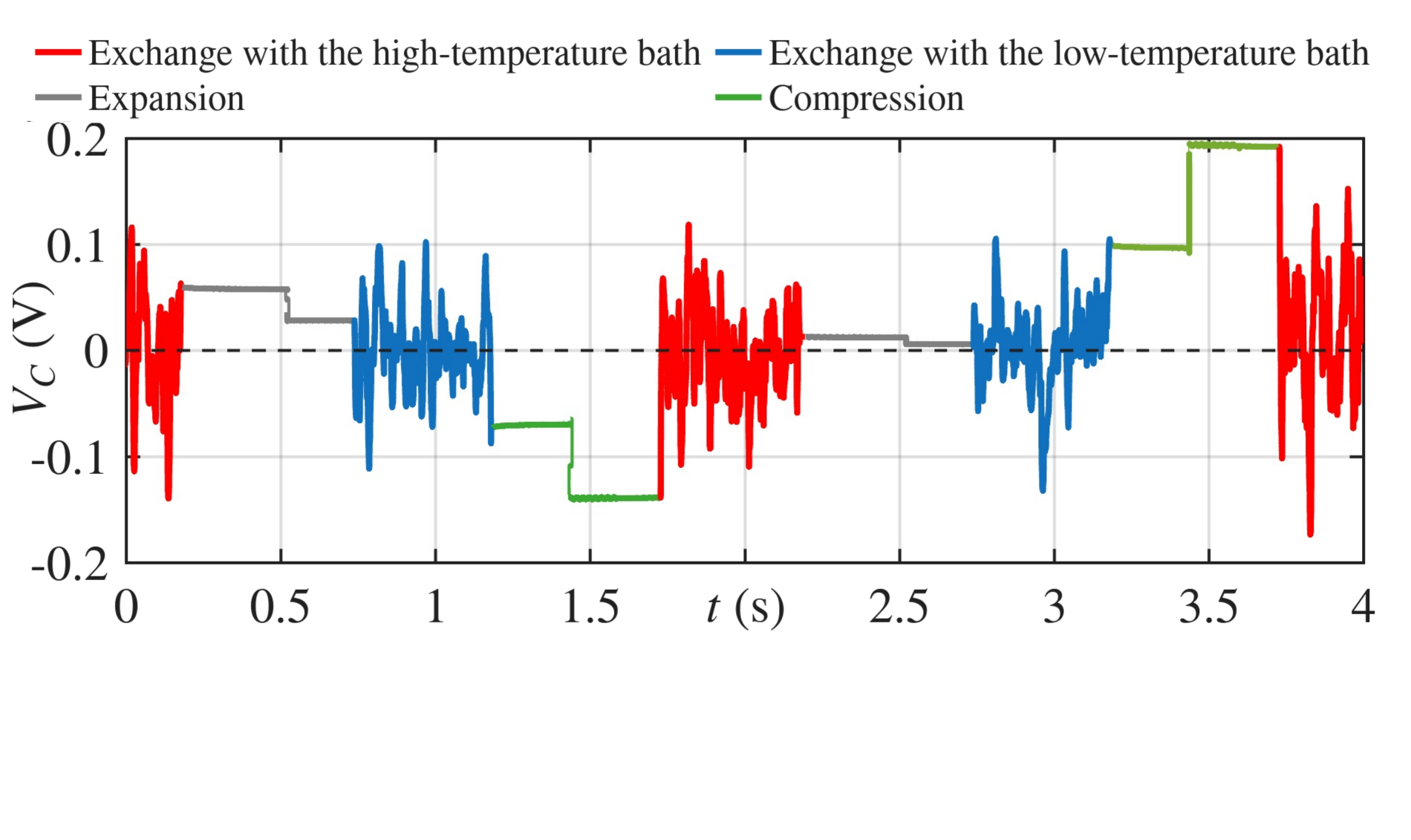}
\caption{Voltage $V_C$ across capacitor $\mathcal{C}$ as a function of time during approximately two consecutive cycles [$\lambda=0.5$, $kT_L=0.87\,kT_H$, and $kT_H=2.16\times10^{-6}$~J].}
\label{fig:example}
\end{figure}

\medskip
\noindent\textit{Experimental results.} Figure~\ref{fig:example} shows the time evolution of the voltage $V_C$ across capacitor $\mathcal{C}$ during two consecutive cycles. While the capacitor is connected to either the hot or the cold bath, $V_C$ fluctuates as a result of the stochastic motion of the corresponding blade. Once disconnected from the bath, the voltage remains constant until the next expansion or compression step. During the expansion, $V_C$ is multiplied by the factor $\lambda$, whereas during the compression it is divided by the same factor. These two operations are independent of the sign of $V_C$.

Because the equilibration with each bath is stochastic, the voltage $V_C$ after steps (1) and (3), and consequently the energies $U_H[n]$ and $U_L[n]$, are random variables. The heat exchanged between the baths and the heat-bearing particle during the $n^{th}$ cycle is therefore
\begin{equation}
\begin{split}
Q_H[n] &= U_H[n]-\frac{U_L[n-1]}{\lambda},\\
Q_L[n] &= U_L[n]-\lambda U_H[n].
\end{split}
\label{eq:flux}
\end{equation}

Accordingly, the net energy transferred from the high-temperature bath to the low-temperature bath is
\begin{equation}
Q_{H\rightarrow L}[n]
=(1+\lambda)\,U_H[n]
-\frac{U_L[n-1]+\lambda U_L[n]}{\lambda}.
\label{eq:net transfer}
\end{equation}
Depending on the stochastic realization of the cycle, $Q_{H\rightarrow L}[n]$ can be either positive or negative. Consequently, an individual cycle may transfer energy either from the high-temperature bath to the low-temperature bath or in the opposite direction.

\begin{figure}[h!]
	\centering
	\includegraphics[height=0.5\columnwidth,trim={0 0cm 0cm 0cm}, clip=true]{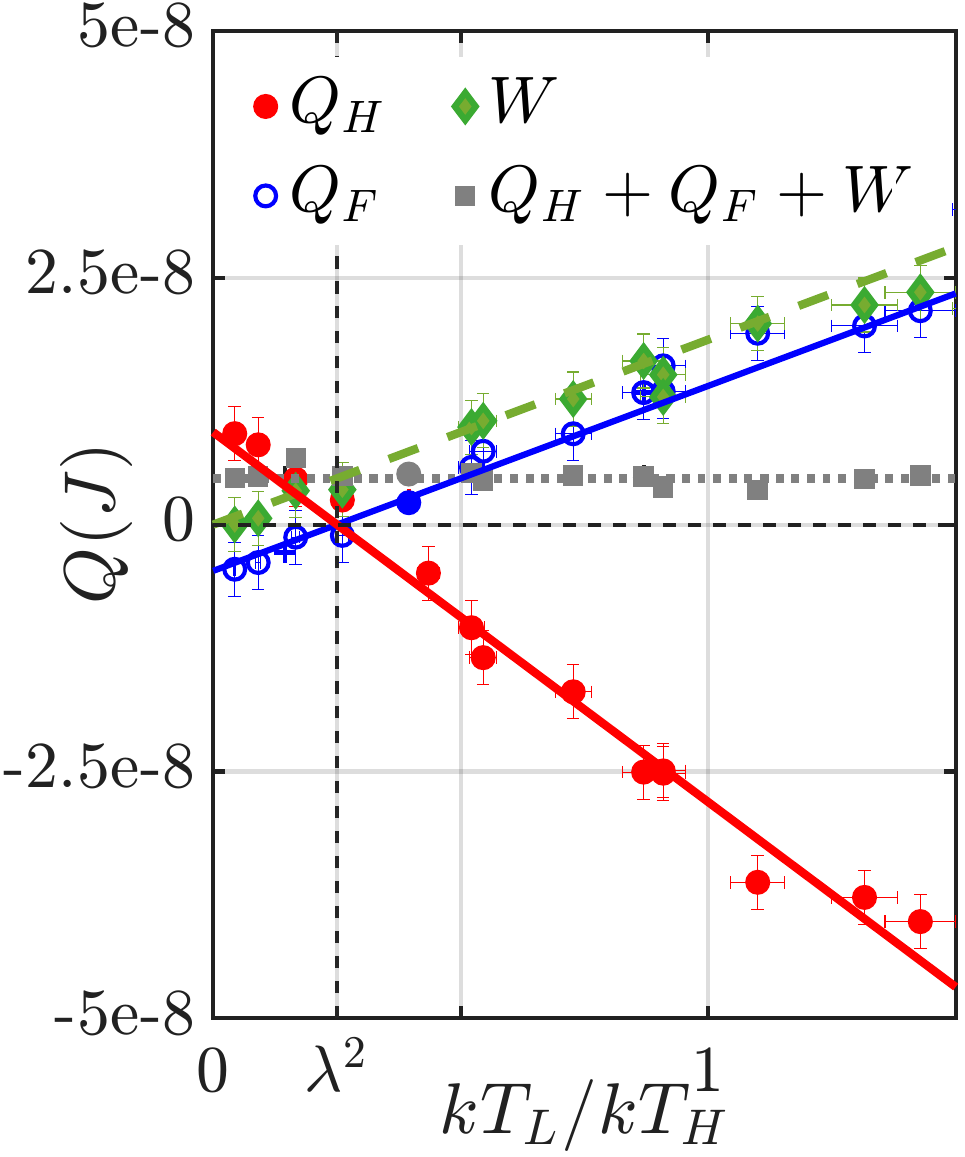}
    (a)
	\hfill
	\includegraphics[height=0.5\columnwidth,trim={0 0cm 0cm 0cm}, clip=true]{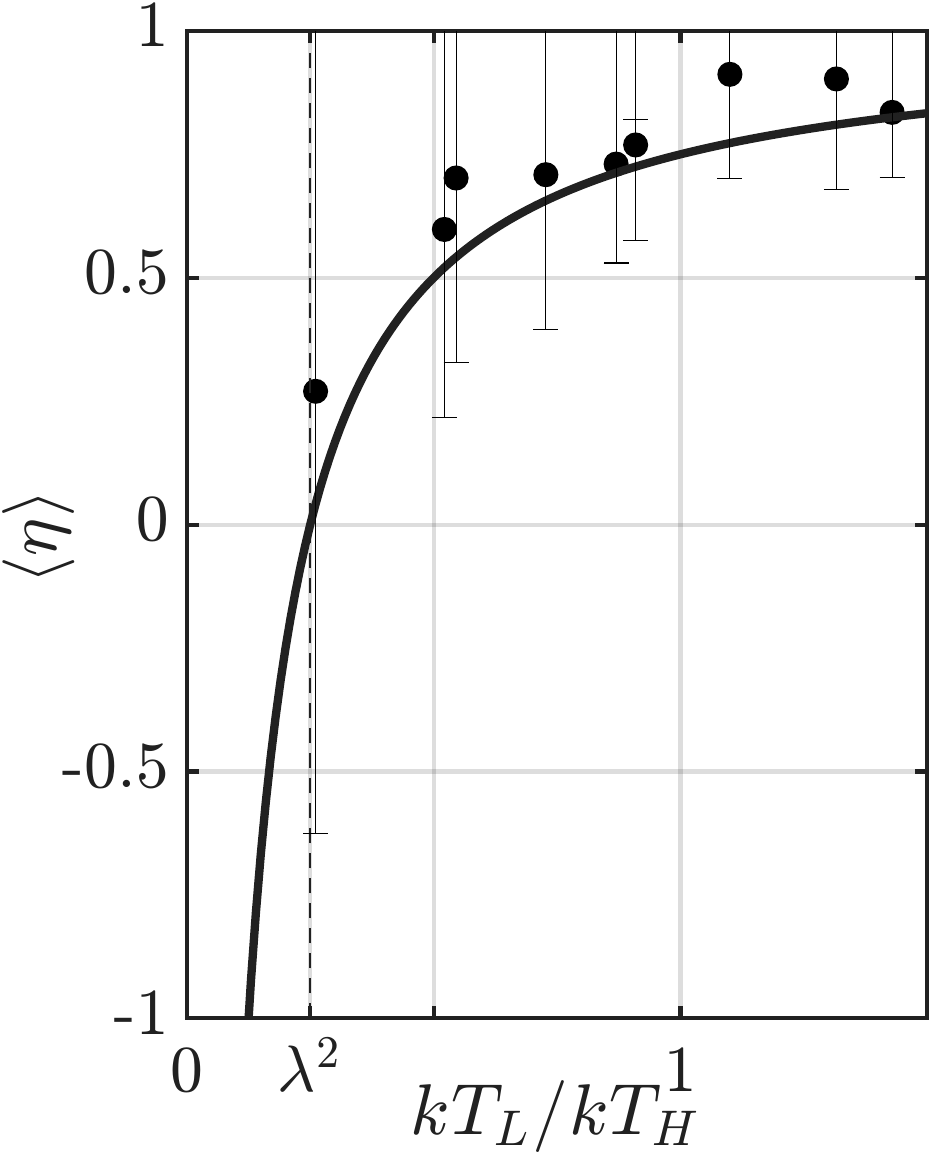}
	(b)
	\caption{(a) Energies $Q_H$ and $Q_L$ provided by the high and low temperature gases to the heat-bearing particle and energy $W$ provided by the power supply to make the machine work as function of the temperature ratio $kT_L/kT_H$ at constant temperature $kT_H$. (b) Resulting average efficiency of the machine, $\langle \eta \rangle$ [Symbols are experimental data. Lines are from Eqs.~(\ref{eq:chaleur}), (\ref{eq:travail}) and (\ref{eq:efficiency}) with $\lambda=0.5$ and $kT_H = 2.16\,10^{-6}$~J].}
	\label{fig:energies}
\end{figure}
Taking the time average of Eqs.~(\ref{eq:flux}) and using $\langle U\rangle=\kappa kT$, we obtain
\begin{equation}
\begin{split}
\langle Q_H \rangle &= \kappa\,\frac{\lambda^2\,kT_H-kT_L}{\lambda^2},\\
\langle Q_L \rangle &= \kappa\,\frac{kT_L-\lambda^2\,kT_H}{\lambda}.
\end{split}
\label{eq:chaleur}
\end{equation}
Both $\langle Q_H\rangle$ and $\langle Q_L\rangle$ change sign when $kT_L/kT_H=\lambda^2$. Averaging Eq.~(\ref{eq:net transfer}) similarly yields
\begin{equation}
\langle Q_{H\rightarrow L}\rangle
=\kappa\,\frac{1+\lambda}{\lambda^2}\left(\lambda^2kT_H-kT_L\right).
\end{equation}
The average work supplied by the external power source during the compression (step 4) is
\begin{equation}
\langle W\rangle
=\frac{1-\lambda}{\lambda^2}\,\kappa\,kT_L.
\label{eq:travail}
\end{equation}
We note that
\begin{equation}
\langle Q_H\rangle+\langle Q_L\rangle+\langle W\rangle
=(1-\lambda)\,\kappa\,kT_H, 
\end{equation}
which corresponds to the energy dissipated during the expansion (step 2).

Figure~\ref{fig:energies} compares the measured values of $\langle Q_H\rangle$, $\langle Q_L\rangle$, and $\langle W\rangle$ with the theoretical predictions of Eqs.~(\ref{eq:chaleur}) and (\ref{eq:travail}) as functions of the temperature ratio $kT_L/kT_H$ for $\lambda=0.5$. The agreement between theory and experiment is satisfactory. As predicted by Eq.~(\ref{eq:chaleur}), the machine extracts heat from the low-temperature bath ($Q_L>0$) when $kT_L/kT_H>\lambda^2$, i.e. when the relative temperature difference is sufficiently small,
\begin{equation}
\frac{kT_H-kT_L}{kT_H}<1-\lambda^2.
\end{equation}

When operating as a refrigerator, the objective is to extract as much energy as possible from the low-temperature bath while minimizing the required input work. We therefore define the average coefficient of performance as
\begin{equation}
\langle\eta\rangle
\equiv
\frac{\langle Q_L\rangle}{\langle W\rangle}
=
\frac{\lambda}{1-\lambda}
\left(
1-\lambda^2\frac{kT_H}{kT_L}
\right).
\label{eq:efficiency}
\end{equation}
If the temperature difference is too large, i.e., $\lambda^2kT_H/kT_L>1$, then $\langle\eta\rangle<0$ and the machine is unable to reverse the natural direction of the heat flow, which remains from the hot bath to the cold bath. Conversely, when $\lambda^2kT_H/kT_L<1$, the machine operates as a refrigerator with positive efficiency. Eq.~(\ref{eq:efficiency}) is compared with the corresponding experimental measurements for $\lambda=0.5$ ($C_1=C_2=10.0\,\mu\text{F}$) in Fig.~\ref{fig:energies}b, showing again satisfactory agreement between theory and experiment.\\

We now turn to the stochastic behavior of the machine. Because granular gases are intrinsically dissipative, the velocity distribution of the grains is non-Gaussian. Consequently, the angular velocity $\omega$ of the blade is also non-Gaussian. Accordingly, the probability distribution of the kinetic energy of the blade, $E_k$, is well described by a stretched-exponential
\begin{equation}
p(E_k)=
\frac{1}{2\,\Gamma\!\left(\frac{1+\mu}{\mu}\right)}
\frac{
\exp\!\left[-\left(\frac{E_k}{kT^*}\right)^{\mu/2}\right]
}
{\sqrt{E_k\,kT^*}}
\label{eq:distribution energie}
\end{equation}
where $\mu$ ranges between 1 (exponential distribution) and 2 (Gaussian distribution). In the granular-gas literature, $\mu$ is typically reported to be close to 1.5 \cite{Losert99,Brey99,Brey03,Barrat03,Brey08,Chastaing16,lagoin2026using}. By definition, the average kinetic energy is the blade temperature, which yields
\begin{equation}
kT^*
=
\frac{3\,\Gamma\!\left(\frac{1+\mu}{\mu}\right)}
{\Gamma\!\left(\frac{3+\mu}{\mu}\right)}
\,kT.
\label{eq:temperature effective}
\end{equation}
Assuming that the blade kinetic energy follows the distribution $p$ proposed in Eq.~(\ref{eq:distribution energie}), denoted $p_L$ or $p_H$ for the low-  and high-temperature baths, we can derive the probability distributions of the work $W$ and of the heat exchanges $Q_H$ and $Q_L$.

We first consider the work required during the compression step. Since
\begin{equation}
W[n]=\frac{1-\lambda}{\lambda}\,U_L[n],
\end{equation}
the work follows the same distribution, $p_L$, as the kinetic energy of the blade in equilibrium with the low-temperature bath. Its probability density therefore reads
\begin{equation}
f_W(W)=
\frac{1}{2\,\Gamma\!\left(\frac{1+\mu}{\mu}\right)}
\frac{
\exp\!\left[-\left(\frac{W}{W^*}\right)^{\mu/2}\right]
}
{\sqrt{W\,W^*}},
\label{eq:distribution_travail}
\end{equation}
where
\begin{equation}
W^*=\frac{1-\lambda}{\lambda^2}\,\kappa\,kT^*,
\end{equation} 
together with Eq.~(\ref{eq:temperature effective}).
Integrating $W\,f_W(W)$ over the interval $[0,\infty[$ recovers the average work $\langle W\rangle$ given by Eq.~(\ref{eq:travail}).


\begin{figure}[b!]
\centering
\includegraphics[height=0.5\columnwidth]{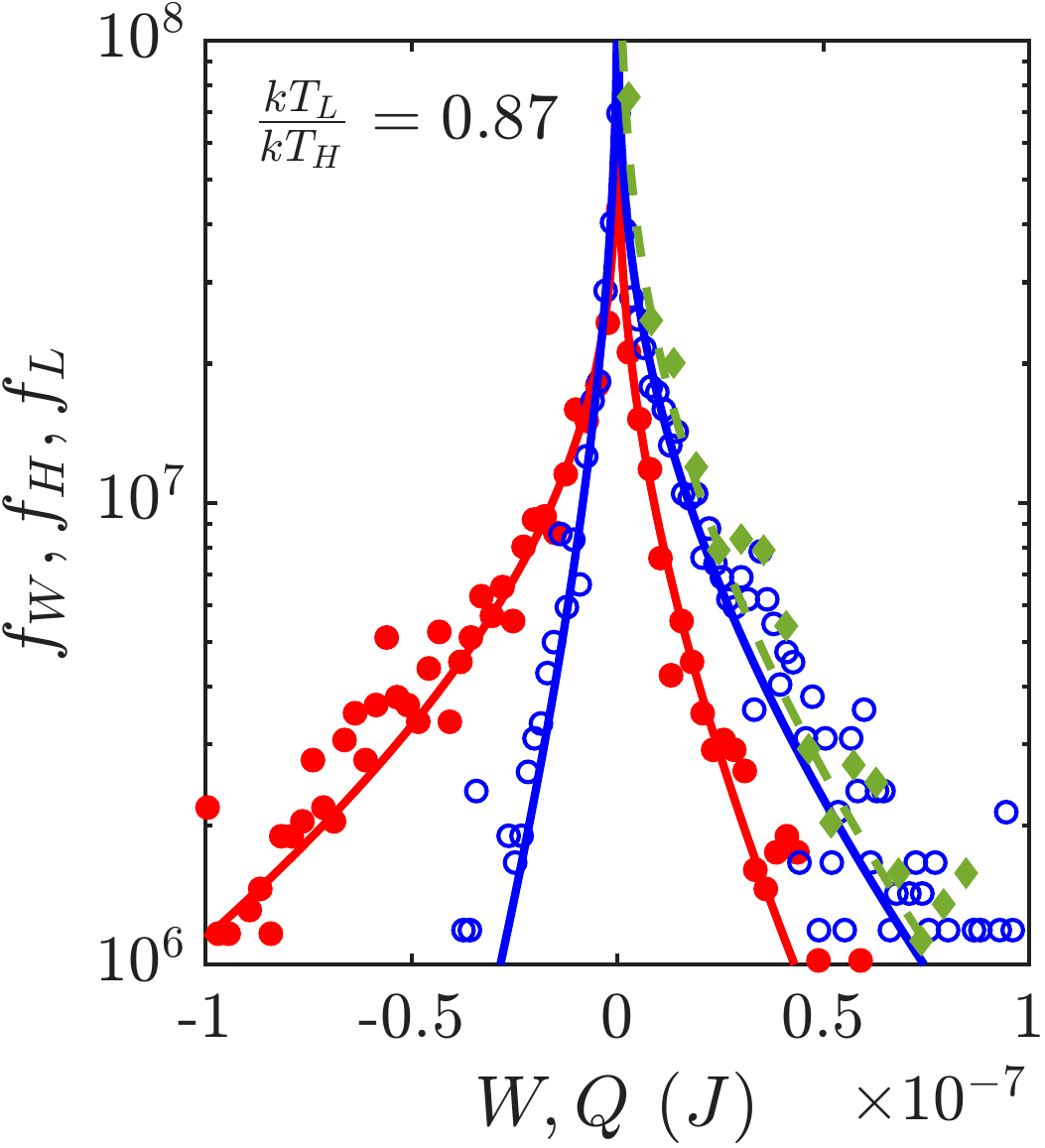}(a)
\hfill
\includegraphics[height=0.5\columnwidth]{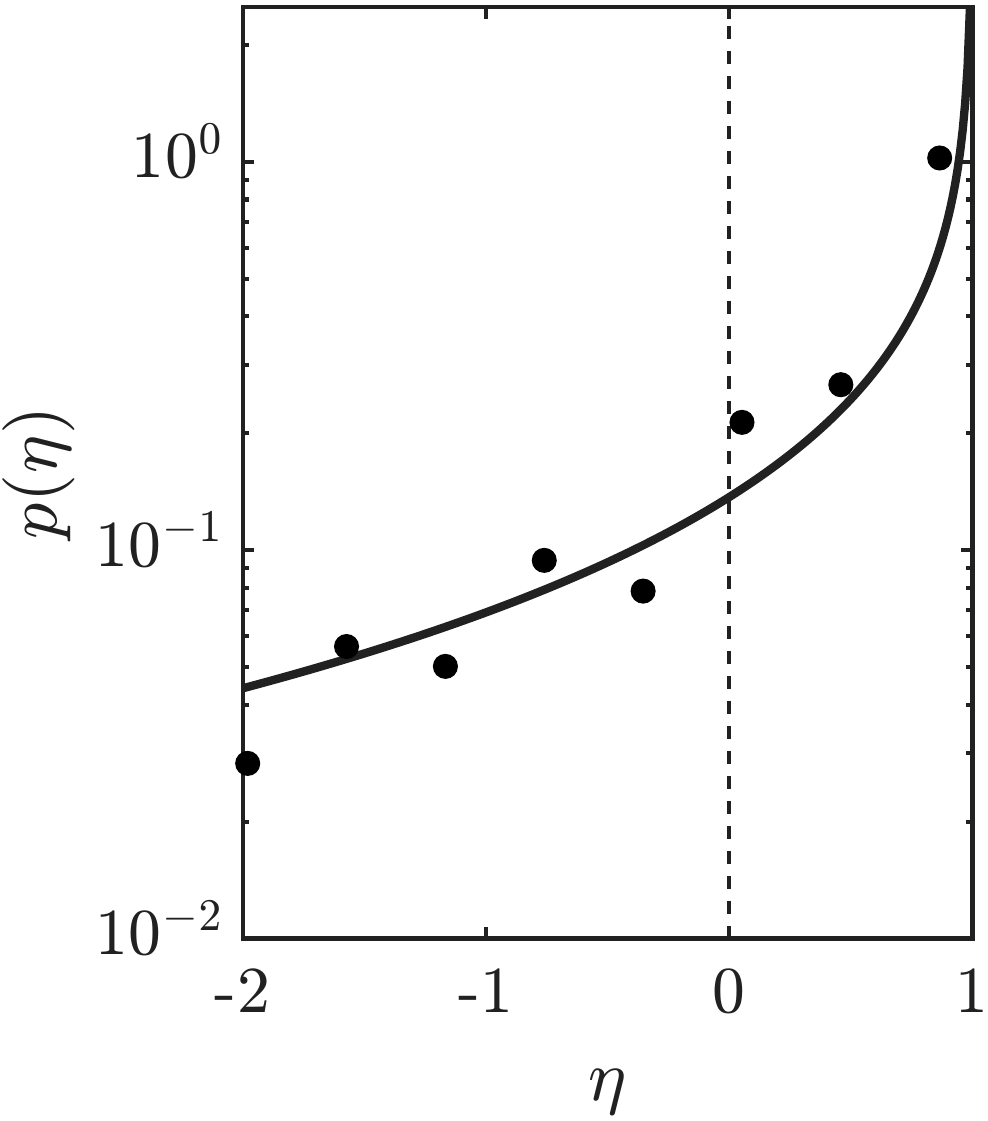}(b)
\caption{(a) Probability density functions (PDFs) of the energy exchanges associated with the heat-bearing particle: heat received from the high-temperature bath ($Q_H$, red), heat received from the low-temperature bath ($Q_L$, blue), and input work required for the compression step ($W$, green). Positive values correspond to energy entering the particle. (b) Probability density function of the cycle efficiency $\eta$, measured for $\langle V_L^2\rangle/\langle V_H^2\rangle = 0.87$ ($kT_H = 2.16\times10^{-6}$~J).}
\label{fig:histograms}
\end{figure}
From Eqs.~(\ref{eq:flux}) and (\ref{eq:distribution energie}), we derive the probability distributions of the exchanged heats $Q_H$ and $Q_L$, which may take either positive or negative values:
\begin{eqnarray}
\begin{split}
f_H(Q_H) &= \frac{\lambda^2}{\kappa} \int_0^\infty p_H\Bigl(y + \frac{Q_H}{\kappa}\Bigr)\,p_L(\lambda^2 y)\, \mathrm{d}y &(Q_H>0),\\
f_H(Q_H) &= \frac{\lambda^2}{\kappa} \int_0^\infty p_H(y)\,p_L\Bigl[\lambda^2\Bigl(y-\frac{Q_H}{\kappa}\Bigr)\Bigr]\, \mathrm{d}y &(Q_H<0)~
\end{split}
\end{eqnarray}
and
\begin{eqnarray}
\begin{split}
f_L(Q_L) &= \frac{\lambda}{\kappa} \int_0^\infty p_L\Bigl[\lambda^2\Bigl(y+\frac{Q_L}{\lambda\kappa}\Bigr)\Bigr]\,p_H(y)\,dy &(Q_L>0),\\
f_L(Q_L) &= \frac{\lambda}{\kappa} \int_0^\infty p_L(\lambda^2 y)\,p_H\Bigl(y-\frac{Q_L}{\lambda\kappa}\Bigr)\,dy &(Q_L<0).
\end{split}
\end{eqnarray}
The resulting distributions are in good agreement with the experimental data (Fig.~\ref{fig:histograms}a).

Since the machine operates through stochastic cycles, the efficiency itself becomes a fluctuating quantity. Such stochastic efficiencies have been studied theoretically for small thermal machines, where the efficiency is defined for individual realizations as the ratio of stochastic output and input energies~\cite{verley2014unlikely,verley2014universal}. We therefore define the efficiency of the $n$th cycle as the amount of energy $Q_L[n]$ extracted from the low-temperature bath divided by the external work $W[n]$ supplied to the machine:
\begin{equation}
\eta[n] \equiv \frac{Q_L[n]}{W[n]} = \frac{\lambda}{1-\lambda} - \frac{\lambda^2}{1-\lambda}\,{\frac{U_H[n]}{U_L[n]}}.
\label{eq:efficiency instant.}
\end{equation}
Here, $U_L[n]$ and $U_H[n]$ are uncorrelated random energies. Consequently, the efficiency is itself a strongly fluctuating quantity that can take values between $-\infty$ and $+\infty$. From Eq.~(\ref{eq:efficiency instant.}), we obtain
\begin{equation}
p(\eta) = \frac{1-\lambda}{\lambda^2}\,\int_0^\infty y\, p_L(y)\, p_H\Bigl[\Bigl(1-\frac{1-\lambda}{\lambda}\,\eta\Bigr) \,\frac{y}{\lambda^2}\Bigr]\,\mathrm{d}y.
\end{equation}
The resulting efficiency distribution is compared with the experimental data in Fig.~\ref{fig:histograms}b. The efficiency is bounded from above by $\lambda/(1-\lambda)$, while it can become arbitrarily negative when the extracted heat is negative. Fluctuating efficiencies of small thermal machines have been studied theoretically in terms of their probability distributions and large-deviation properties~\cite{verley2014unlikely,verley2014universal}. In particular, these works identify universal properties of efficiency fluctuations in the long-time limit based on fluctuation relations. Manikandan \textit{et al.} subsequently extended this framework from finite-state machines to arbitrary state spaces and identified the conditions required for these universal features~\cite{manikandan2019efficiency}. Our experiment addresses a complementary regime: we resolve the efficiency of individual cycles and compare its full probability distribution with a statistical model based on the measured energy distributions, while the reservoirs themselves are maintained in strongly non-equilibrium steady states. The quantitative agreement demonstrates that single-cycle efficiency fluctuations can be predicted without invoking the universal long-time properties considered in Refs.~\cite{verley2014unlikely,verley2014universal,manikandan2019efficiency}.\\

{\it In conclusion}, we have realized experimentally a refrigerator whose working fluid is reduced to a single Brownian degree of freedom successively coupled to two granular heat baths maintained in non-equilibrium steady states. Owing to the macroscopic energy scale of the granular gases, the stochastic heat and work exchanged during individual thermodynamic cycles can be resolved directly, providing experimental access to cycle-to-cycle thermodynamic fluctuations far from the thermodynamic limit.

Despite the strong fluctuations of individual cycles and the nonequilibrium nature of the reservoirs, a statistical-thermodynamic description quantitatively accounts not only for the average operation of the machine, but also for the full probability distributions of the exchanged heat, supplied work, and cycle efficiency. In particular, the experimentally measured distribution of single-cycle efficiencies is quantitatively reproduced without adjustable parameters. This demonstrates that stochastic thermodynamic quantities remain quantitatively predictable even for a single fluctuating degree of freedom. The realization and description of a single-particle heat pump confirm that thermodynamics is a theory not limited to the regime of a large number of particles.


Beyond the realization of a stochastic refrigerator, our work establishes {such a macroscopic device} as a versatile platform for experimentally investigating stochastic thermal machines outside both the thermodynamic limit and equilibrium. The ability to resolve {in time} individual {trajectories} opens the possibility of studying more elaborate cycles, finite-time operation, feedback-controlled machines, and interacting stochastic working fluids, providing new experimental tests of nonequilibrium statistical physics.

\bibliography{refs}

\end{document}